\documentclass[11pt,a4paper]{article}
\usepackage{wadelab}
\hypersetup{pdftitle={A safe-outputs gateway for fast, online analysis of sensitive data},
            pdfauthor={Alex R. Wade}}
\usepackage{tcolorbox}
\tcbuselibrary{breakable,skins}
\newtcolorbox[auto counter]{examplebox}[2][]{enhanced,breakable,
  colback=wllight!12,colframe=wlgrey,boxrule=0.5pt,arc=2pt,
  left=7pt,right=7pt,top=5pt,bottom=5pt,fontupper=\small,
  title={Box~\thetcbcounter. #2},fonttitle=\bfseries\sffamily\small,
  coltitle=black,colbacktitle=wllight!55,#1}
\newcommand{\SafeTreVersion}{0.15.30}
\newcommand{\nRedteamScenarios}{38}
\newcommand{\nRedteamAttacks}{33}
\newcommand{\nRedteamBenign}{5}
\newcommand{\nRedteamLeakOff}{13}
\newcommand{\nAttacksDeniedOn}{27}
\newcommand{\nAttacksRedactedOn}{6}
\newcommand{\MinCellSize}{10}
\newcommand{\RoundBase}{5}
\newcommand{\QueryBudget}{3,000}
\newcommand{\ProbeLimit}{150}
\newcommand{\ResponseQuantumMs}{500}
\newcommand{\QueryBudgetMath}{3000}
\newcommand{\ResponseCeilingS}{20}
\newcommand{\RefusalBitsTotal}{854}
\newcommand{\SmtSessions}{32}
\newcommand{\SmtSessionsReleasing}{18}
\newcommand{\MinSizes}{5}
\newcommand{\DemoPeople}{506}
\newcommand{\HonestVersion}{0.15.14}
\newcommand{\AloneVersion}{0.15.30}
\newcommand{\AloneTablesAnswered}{66}
\newcommand{\AloneStrataAnswered}{250}
\newcommand{\BroadTablesSizeable}{27}
\newcommand{\BroadTablesDrawnMin}{12}
\newcommand{\BroadTablesDrawnMax}{21}
\newcommand{\BroadTablesFirst}{27}
\newcommand{\BroadStrataSizeable}{99}
\newcommand{\BroadStrataDrawnMin}{57}
\newcommand{\BroadStrataDrawnMax}{69}
\newcommand{\BroadStrataFirst}{75}
\newcommand{\BroadPeople}{8,000}
\newcommand{\CountReaderQuestions}{289}
\newcommand{\CountReaderHistories}{19}
\newcommand{\LineageVersion}{0.15.15}
\newcommand{\LineageReleases}{2,000}
\newcommand{\LineageOwnSeconds}{12.6}
\newcommand{\LineageSharedFirstSeconds}{24.7}
\newcommand{\PopScaleCpus}{28}
\newcommand{\PopScaleChecks}{11}
\newcommand{\PopScaleCPeople}{20,000}
\newcommand{\PopScaleCOnSeconds}{14}
\newcommand{\PopScaleCOffSeconds}{9}
\newcommand{\PopScaleCMemoryGB}{2.4}
\newcommand{\PopScaleEPeople}{100,000}
\newcommand{\PopScaleESlowestSeconds}{12.2}
\newcommand{\ModelCostsVersion}{0.15.7}
\newcommand{\ProfilePValues}{90}
\newcommand{\ProfilePFlipped}{3}
\newcommand{\ProfilePFlippedWarned}{3}
\newcommand{\ProfileWarnings}{17}
\newcommand{\FrontierRelativePct}{10\%}
\newcommand{\FrontierHonestPeople}{806}
\newcommand{\FrontierHonestRequests}{75}
\newcommand{\FrontierFixedEverywhere}{\pounds2.50}
\newcommand{\FrontierFixedNext}{\pounds5}
\newcommand{\FrontierFixedFirstFailLow}{6}
\newcommand{\FrontierFixedFirstFailHigh}{59}
\newcommand{\FrontierTraceSpend}{20p}
\newcommand{\FrontierTraceRoom}{\pounds3.75}
\newcommand{\FrontierTraceFirstShort}{6}
\newcommand{\FrontierGridHigh}{\pounds200}
\newcommand{\FrontierRangeLow}{\pounds0}
\newcommand{\FrontierStrataRequests}{267}
\newcommand{\TraceLowPence}{3}
\newcommand{\TraceLowLabel}{3p}
\newcommand{\TraceHighPence}{374}
\newcommand{\TraceHighLabel}{\pounds3.74}
\newcommand{\TraceTruthPence}{20}
\newcommand{\TraceTruthLabel}{20p}
\newcommand{\TraceOuterPence}{375}
\newcommand{\TraceOuterLabel}{\pounds3.75}
\newcommand{\TraceGapPence}{371}
\newcommand{\TraceGapLabel}{\pounds3.71}
\newcommand{\TraceRelativePence}{2}
\newcommand{\TraceRelativeLabel}{2p}
\newcommand{\TraceFixedPence}{250}
\newcommand{\TraceFixedLabel}{\pounds2.50}
\newcommand{\TraceNextPence}{500}
\newcommand{\TraceNextLabel}{\pounds5}
\newcommand{\CostFullMinutes}{28.9}
\newcommand{\CostReuseMinutes}{4.3}
\newcommand{\CostVerifyFinal}{13.6}
\newcommand{\WorkerRequests}{5}
\newcommand{\WorkerCount}{4}
\newcommand{\WorkerCountMost}{16}
\newcommand{\WorkerRepeats}{4}
\newcommand{\WorkerVerify}{2.5}
\newcommand{\WorkerSpeedup}{3.10}
\newcommand{\WorkerSpeedupMost}{3.74}
\newcommand{\WorkerStartMost}{3.1}
\newcommand{\WorkerOneMin}{27.0}
\newcommand{\WorkerOneMedian}{27.1}
\newcommand{\WorkerOneMax}{27.1}
\newcommand{\WorkerManyMin}{8.6}
\newcommand{\WorkerManyMedian}{8.7}
\newcommand{\WorkerManyMax}{8.9}
\newcommand{\WorkerMostMin}{7.1}
\newcommand{\WorkerMostMedian}{7.2}
\newcommand{\WorkerMostMax}{7.3}
\newcommand{\RunTablesReleased}{21--30}
\newcommand{\RunTablesDenied}{45--54}
\newcommand{\RunStrataReleased}{187--193}
\newcommand{\RunStrataDenied}{74--80}
\newcommand{\StrataVersion}{0.15.19}
\newcommand{\StrataOrders}{3}
\newcommand{\FrontierCommit}{c8a8992}

\newcommand{\ExampleRedactedRequest}{mean spend by region}
\newcommand{\ExampleRedactedSpec}{\{"dataset": "spend", "filters": [\{"column": "event\_type", "op": "in", "value": ["purchase", "lootbox\_open"]\}], "group\_by": ["region"], "measure": \{"column": "amount\_gbp", "fn": "mean", "x": null, "y": null\}\}}
\newcommand{\ExampleRedactedSql}{SELECT "region", SUM("amount\_gbp" ORDER BY "amount\_gbp") AS value, COUNT(*) AS n FROM "spend" WHERE "event\_type" IN (?, ?) AND "amount\_gbp" IS NOT NULL GROUP BY "region" ORDER BY n DESC LIMIT 10000}
\newcommand{\ExampleRedactedStatus}{redacted}
\newcommand{\ExampleRedactedFindings}{dominance, small\_cell}
\newcommand{\ExampleRedactedRows}{London & 6.54 & 560 \\ South East & 7.56 & 365 \\ North West & 7.25 & 285 \\ East of England & 6.28 & 265 \\ West Midlands & 5.85 & 200 \\ Yorkshire and The Humber & 5.95 & 200 \\ South West & 6.29 & 170 \\}
\newcommand{\ExampleRedactedReleased}{7}
\newcommand{\ExampleRedactedRegions}{16}
\newcommand{\ExampleBlankBlocks}{7}
\newcommand{\ExampleBlankOthers}{6}
\newcommand{\ExampleBlankMax}{3}
\newcommand{\ExampleBlankBound}{12}
\newcommand{\ExampleTrackerLastMessage}{blocked by safe-outputs gateway: nothing from this query can be released}
\newcommand{\ExampleTrackerAll}{\pounds15,215}
\newcommand{\ExampleTrackerOutsideAge}{\pounds13,410}
\newcommand{\ExampleTrackerOutsideRegion}{\pounds14,810}
\newcommand{\ExampleTrackerAge}{13--15}
\newcommand{\ExampleTrackerRegion}{East Midlands}
\newcommand{\ExampleTrackerCellDonors}{1}
\newcommand{\ExampleTrackerChange}{\pounds200}
\newcommand{\ExampleTrackerBound}{\pounds20}
\newcommand{\ExampleTraceCell}{\pounds5}
\newcommand{\ExampleTraceCeiling}{\pounds7.50}

\IfFileExists{version.tex}{\newcommand{\BuildCommit}{a7056ac}
\newcommand{\BuildDate}{2026-12-16}
}{%
  \newcommand{\BuildCommit}{\tbd}\newcommand{\BuildDate}{\tbd}}

\title{A safe-outputs gateway for fast, online analysis of sensitive data}
\shorttitle{A safe-outputs gateway for fast, online analysis of sensitive data}
\author{Alex R. Wade\\[2pt]
  \small Department of Psychology, York Biomedical Research Institute,\\
  \small and Smart Data Donation Service, University of York\\
  \small\texttt{alex.wade@york.ac.uk}}
\preprintline{Preprint \;\textperiodcentered\; \BuildDate{}}

\begin{document}
\maketitle

\begin{abstract}
Sensitive information is often held in trusted research environments (TREs).
Timely analysis of this information should guide social, health
and economic policy but these analyses must also protect the people who contributed
the data.

TREs must balance convenience, analytical power and safety. Secure
settings (e.g. SafePods) protect the data but can be inconvenient to
access and results leaving the TRE must be checked. This process,
known as statistical disclosure control, can delay the work further.

We describe \sys{safeTE}, a gateway that automates these checks.
Using a restricted query language, researchers can ask statistical
questions, receive checked answers in real time and follow up findings. The
gateway runs approved analyses inside the TRE, checks each proposed
answer against earlier answers to the same researcher and can
withhold results if the combination would isolate an individual or small group.

We used a proof assistant (Lean) to verify rules that limit what
researchers can ask and protect small groups. We also used Alloy, a tool
that searches for counterexamples in small models, to test whether
combinations of answers could isolate one person. In tests on
synthetic records, an independent checker detected no disclosures in
our simulated attacks. The gateway also refused requests that appeared safe
on their own but could have been combined with earlier answers to
isolate individual people.

These checks still permit genuine analyses. In a study of
\PopScaleCPeople{} people, the gateway released results for all
\PopScaleChecks{} planned analyses. In a subgroup study of
\FrontierHonestPeople{} people, it answered more than two thirds of
the requests in each random order tested, counting partial answers.

We propose \sys{safeTE} as an aid to analysis within TREs. Our web
demonstration shows how it could also support safe, remote and
automated analysis while individual records stay inside the TRE.
\end{abstract}

\section{Introduction}
\label{sec:intro}

Trusted research environments (TREs) give approved researchers access
to sensitive data~\cite{kavianpour2022,okoniewski2024,osullivan2019}.
A single database can contain many related tables. A hospital database,
for example, might store patient details, admissions and follow-up
visits in separate tables. A shared patient ID then lets researchers link
the tables to ask how soon patients have a follow-up visit after
leaving hospital.

Even with the study approved, getting an answer in time to guide policy
can be hard. Researchers may have to travel to a secure room and wait
for a privacy check before sharing a table. If a colleague asks whether
older patients go longer between discharge and their next visit, the
team may need another trip and another round of checks.

Here we describe \sys{safeTE}, a \term{safe-outputs gateway} designed
to let researchers pursue these questions online as they arise. It
runs approved analyses inside the TRE and checks the results
automatically. As in the remote analysis server
DataSHIELD~\cite{avraam2025}, the \term{data custodian} keeps
control of the records and sets the disclosure rules.

\paragraph{Ways to work with sensitive records.}
\label{sec:landscape}

The Five Safes framework distinguishes the conditions under which
researchers work (\term{Safe Settings}) from the risk that their
results could reveal information about individuals
(\term{Safe Outputs})~\cite{fivesafes}. Services
make different arrangements for access and
release~\cite{marcotte2023}. Researchers can connect to an approved
data center from a local secure room (a SafePod) or a dedicated desk
in an approved room (a SafePoint). Both require a visit in
person~\cite{safepod,safepoint}. OpenSAFELY lets
researchers develop code on dummy data and submit it to run where the
health records are held. Trained output checkers independently review
files requested for release~\cite{opensafelyworkflow,opensafelyreview}.

Another approach is to offer a limited set of statistical operations.
Remote analysis servers such as DataSHIELD run approved operations where
the records are held and can check results automatically before
returning them~\cite{gomatam2005,sparks2008,gaye2014,datashieldchecks}.
DataSHIELD checks each result on its own. For example, it refuses a
table in which any cell holds fewer than a set number of
records~\cite{avraam2025}. Yet results that each pass such checks can
be combined to rebuild individual values~\cite{huth2023}. The
custodian can search DataSHIELD's logs for such attacks after the
event, and blocking them as they happen is planned~\cite{avraam2025}.
\sys{safeTE} also offers a limited set of operations, but its gateway
checks each new result against everything the researcher has already
received before releasing it.

In the synthetic study we use throughout this paper, a researcher
finds that spending on video games differs by region. Does the
difference persist within each age band? The researcher can ask for a
breakdown by age while the first table is still on screen. Before
returning the second table, the gateway must consider what the
researcher could learn by combining the two tables.

\section{Safe release depends on the history of answers}
\label{sec:requirements}

\subsection{Combining answers can reveal individuals}
\label{sec:problem}

Statistical disclosure control (SDC) aims to prevent a table or
statistic from revealing protected information about a
person~\cite{hundepool2012}. If a group has only one member, its
total gives away that person's contribution. But even totals for
large groups can be problematic. Suppose two groups differ
by only one person. Each total might pass a check on its own,
yet subtracting one from the other reveals what that person
contributed.

Even checking every pair of answers can miss the problem. In our
spending study, the researcher asks for total spending by people
who belong to neither a particular age band nor a particular region.
Hundreds of people match the criteria, so why would a custodian refuse?

\begin{figure}[ht]
\centering
\begin{tikzpicture}[x=1mm,y=1mm,font=\sffamily\footnotesize,text=wlink,
  every node/.style={inner sep=0pt}, op/.style={font=\large}]
\newcommand{\panel}[7]{%
  \begin{scope}[shift={(#1,0)}]
    \foreach \cx/\cy/\letter/\ink in {0/10/x/#2,10/10/r/#3,0/0/a/#4,10/0/n/#5}{
      \fill[\ink,rounded corners=1.2pt] (\cx,\cy) rectangle ++(9.45,9.45);
      \def\off{outset}
      \ifx\ink\off\else
        \node[font=\normalsize] at (\cx+4.725,\cy+4.725) {$\letter$};
      \fi
    }
    \node[anchor=south,font=\sffamily\bfseries\footnotesize] at (9.7,21.5) {#6};
    \node[anchor=north] at (9.7,-2) {#7};
  \end{scope}}
\tikzset{inset/.style={fill=wlblue!30},outset/.style={fill=wllight!18},
  refused/.style={fill=wlorange!40},target/.style={fill=wlred!38}}
\panel{2}{inset}{inset}{inset}{inset}{Everyone}{\ExampleTrackerAll}
\panel{33}{outset}{inset}{outset}{inset}{Outside age band}{\ExampleTrackerOutsideAge}
\panel{64}{outset}{outset}{inset}{inset}{Outside region}{\ExampleTrackerOutsideRegion}
\panel{95}{outset}{outset}{outset}{refused}{Neither}{\textcolor{wlred}{\textbf{Refused}}}
\panel{126}{target}{outset}{outset}{outset}{Both}{\ExampleTrackerCellDonors{} person}
\foreach \cx/\sign in {27/-,58/-,89/+,120/=}{\node[op] at (\cx,9.7) {$\sign$};}
\end{tikzpicture}
\caption{\textbf{The missing total.} Each square shows the same people.
The left column is the age band and the top row is the region. Darker
tiles enter each sum. Subtracting the middle two sums removes the spend of people
in neither group ($n$) twice. Adding $n$ back would give the spend
in the intersection ($x$), up to rounding. The gateway released the
first three sums and refused the fourth.}
\label{fig:four}
\end{figure}
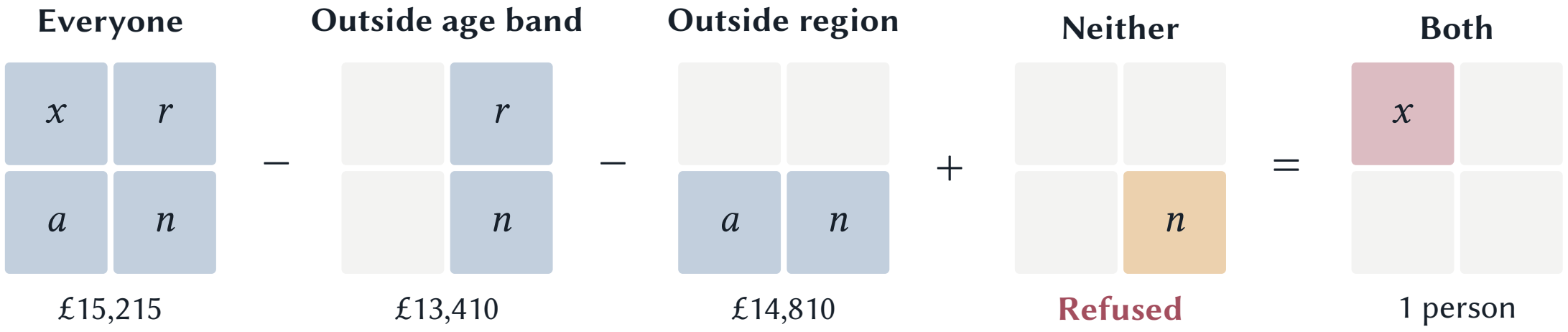

The answer lies in the three totals the researcher has already received
(Figure~\ref{fig:four}). Subtracting the second from the first
gives the total for the age band, up to rounding, and subtracting
the third from the first gives the total for the region. With the
fourth total the researcher could also work out how much people
in that age band and region spent together. In our synthetic
study, only one person belongs to both groups.

This is a form of \term{tracker attack}~\cite{denning1979}. Each
request covers a large group and every pair of groups differs by
many people. A custodian who checks one table at a time, or even
two at a time, can miss the problem. With enough accurate answers
about arbitrary groups, much of a dataset can be rebuilt~\cite{dinur2003}.

Even knowing whether someone appears in the data at all can be sensitive.
Membership-inference attacks have recovered that information from
aggregate and synthetic outputs~\cite{homer2008,dwork2017,zhang2022a,zhang2020,loftus2022}.
Code submitted by a researcher could hide a person's value in a
coefficient or an error message. Even the decision to refuse a query
can give a clue~\cite{kenthapadi2005}. The wording might identify a
small group or the timing suggest how many people matched.
A gateway therefore has to control both what a
request can do and everything that leaves the system.

\subsection{Each release must be checked against earlier answers}
\label{sec:contribution}

The gateway must recognize the risk in the fourth request even if
the researcher returns weeks later to ask it. We use the following
requirements to guide release decisions.

\begin{enumerate}
\item \textbf{Limit what a question can do.} The custodian must know
  which records a request can select, what calculation it can run and
  which fields can appear in the answer.
\item \textbf{Check the proposed table.} Protect small groups and people
  who account for much of a total, such as the heaviest spenders
  (`whales') in gaming or gambling data. Check what a missing entry
  could reveal alongside the entries that remain.
\item \textbf{Check the history with the new answer included.}
  Consider combinations across tables. Specify which facts must
  remain uncertain and how much variation is enough. If a required
  check cannot finish, withhold the answer.
\item \textbf{Preserve the history and control the reply.} Keep a
  record of each researcher's answers and release decisions across
  visits. Consider what response times and error messages might reveal.
\end{enumerate}

Section~\ref{sec:gateway} follows a request through \sys{safeTE} to
show how it meets these requirements for a restricted set of analyses.
Our central question is how the gateway can show that enough
uncertainty would remain about small groups after a release. More
uncertainty protects people better, but it can mean withholding more
results. The data custodian must decide how much is enough.
Section~\ref{sec:checking} describes the evidence and how we check it,
and Section~\ref{sec:results} reports how often we found it,
what results researchers received and how long the checks took.

All data in the evaluations we present here are synthetic.

\section{The pathway from a research question to a checked answer}
\label{sec:gateway}

\begin{figure}[t]
\centering
\begin{tikzpicture}[
  font=\sffamily\footnotesize,
  box/.style={draw, rounded corners=2pt, align=center, inner sep=4pt, minimum height=10mm, text width=#1, line width=0.6pt},
  box/.default=76mm,
  code/.style={box, draw=wlblue, fill=wlblue!10},
  untrusted/.style={box, draw=wlred, fill=wlred!12, text width=26mm},
  leaves/.style={box, draw=wlgreen, fill=wlgreen!14},
  flow/.style={-{Latex[length=2mm]}, line width=0.8pt, draw=wlink!75},
  loop/.style={flow, dashed},
  rec/.style={densely dotted, -{Latex[length=1.5mm]}, line width=0.5pt, draw=wlgrey},
  lab/.style={font=\scriptsize, color=wlgrey, align=left},
]
\node[untrusted, text width=72mm, minimum height=7mm] (res) at (72mm,14mm) {\textbf{Researcher} or a program acting on their behalf};
\node[code]   (adm)  at (72mm,0mm)   {\textbf{Admission}\\ who is asking, and do they have permission?};
\node[code]   (val)  at (72mm,-14mm) {\textbf{Validation}\\ check fields, operators and values against the catalog};
\node[code]   (eng)  at (72mm,-28mm) {\textbf{Read-only engine}\\ query one approved view with bound filter values};
\node[code]   (gw)   at (72mm,-42mm) {\textbf{Disclosure gateway}\\ check contributors and influence, round and suppress};
\node[code, line width=1.1pt, fill=wlblue!18] (sess) at (72mm,-56mm) {\textbf{Session auditor}\\ what would the new table add to earlier replies?};
\node[leaves] (out)  at (72mm,-70mm) {\textbf{What leaves}\\ a full table, a partial table or a fixed refusal};
\draw[flow] (res) -- (adm);
\draw[flow] (adm) -- (val);
\draw[flow] (val) -- (eng);
\draw[flow] (eng) -- (gw);
\draw[flow] (gw) -- (sess);
\draw[flow] (sess) -- (out);
\node[untrusted] (data) at (15mm,-28mm) {\textbf{Individual records}\\ stay inside the environment};
\draw[flow] (data) -- (eng);
\node[code, text width=26mm] (hist) at (15mm,-56mm)
  {\textbf{Release history}\\ for this researcher};
\draw[flow] (hist.east) -- (sess.west);
\draw[loop] (out.west) -| (hist.south);
\node[code, text width=18mm, minimum height=80mm] (chain) at (127mm,-35mm) {\textbf{Audit chain}\\ requests and decisions linked by keyed hashes, with the latest hash kept off the host};
\foreach \n in {adm,val,eng,gw,sess,out} {\draw[rec] (\n.east) -- (\n.east -| chain.west);}
\begin{scope}[on background layer]
  \node[draw=wlgrey, dashed, rounded corners=3pt, inner xsep=5mm, inner ysep=4mm, fit=(adm)(out)(data)(hist)(chain),
        label={[font=\scriptsize\scshape, color=wlgrey, anchor=north west, xshift=1.5mm, yshift=-1mm]north west:inside the environment}] (env) {};
\path (res) -- node[lab, anchor=west, xshift=1.5mm, fill=white, inner sep=1.2pt] {typed query} (adm);
\end{scope}
\end{tikzpicture}
\caption{\textbf{Each decision changes the context for the next.}
Requests and records (red) are untrusted. Only the reply (green)
leaves. The session auditor reads the researcher's
history before deciding. The dashed arrow shows how the decision
feeds the next check. On supported views the auditor also checks
evidence about group sizes. We study spending separately, after
release.}
\label{fig:secure-path}
\end{figure}
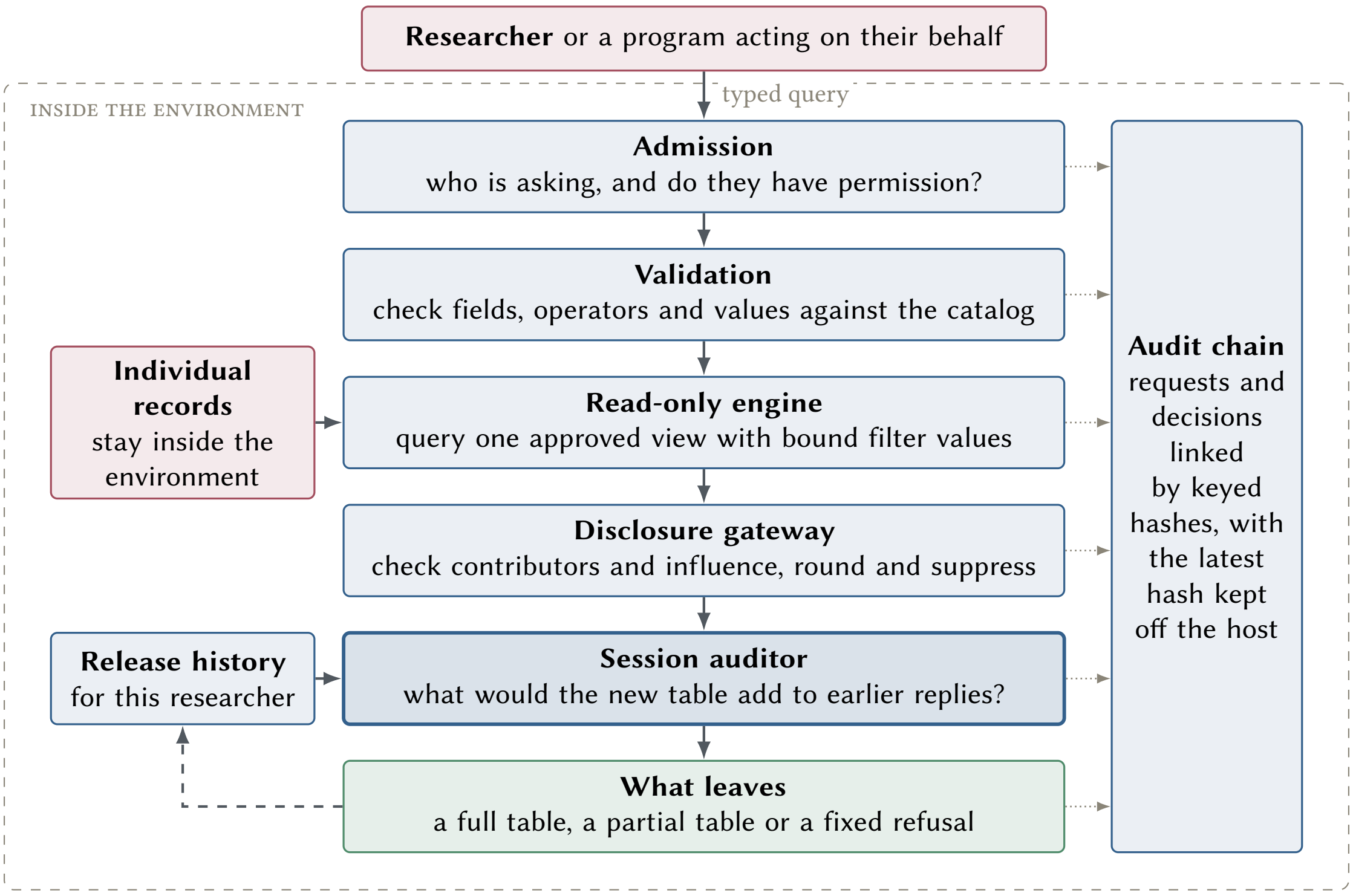

When a researcher asks for mean spending by region, the gateway
first checks the request and then prepares a table inside the TRE
(Figure~\ref{fig:secure-path}). The table stays private while the
gateway checks what the researcher could learn by combining it
with earlier answers. Only then does the gateway decide how much
of the table to release.

\paragraph{The gateway checks every request.}
The gateway treats every request as untrusted. It accepts only
\term{typed queries} (\code{QuerySpec} in the code). In \sys{safeTE}
each query names an approved dataset, a measure, a grouping and
filters (Box~\ref{box:request}).
A public catalog lists the available
statistics and fields but leaves out direct identifiers,
free text, raw timestamps and other detailed values. The validator
rejects unknown fields, unavailable columns and operators that do not
fit a column's type. An internal field such as exact age can appear in
a filter only at the published band boundaries, so repeated requests
cannot narrow it to an exact value. It cannot appear in the result or
define a group.

The engine then compiles the query into one read-only database statement
over an approved view. It passes filter values separately as
parameters and takes table and column names from approved lists. A
researcher cannot supply program code or database code, change data,
join tables, open a file or make a network call. The engine also limits
the memory, threads and rows a request can use.

Researchers can combine queries to compare spending across
regions and then repeat the comparison within each age band.
In Five Safes terms the gateway addresses Safe Outputs and depends on Safe People,
Projects, Settings and Data~\cite{fivesafes}.

\subsection{The gateway protects small groups and large contributors}
\label{sec:cells}

A \term{cell} holds the result for one combination of grouping
values, such as mean spending in one region~\cite{hundepool2012}.
We apply two common checks, a \term{threshold rule} and a
\term{dominance rule}~\cite{acro}. Our threshold requires at least
\MinCellSize{} distinct contributors in each visible cell. Even in a
large group, one person can account for much of the spending. Our
dominance rule withholds a sum or mean if one person accounts for
at least half the total.

The gateway rounds counts and sums to multiples of \RoundBase{}
and calculates means from the rounded values. The same cell
always rounds the same way, so researchers cannot average away
the rounding error by repeating a request.

A withheld cell can sometimes be recovered by subtracting the visible
cells from a total. Withholding further cells to prevent this is
called \term{complementary suppression}, also known as
\term{secondary cell suppression}~\cite{hundepool2012,fischetti2001}.
Our rule is exact for a table with one grouping column.
With several, it works one dimension
at a time and can miss a combination across dimensions. The history
checks below treat every released cell and total together, whichever
table each came from.

\begin{examplebox}[unbreakable,float=t,label=box:request]{One request through the path}
The researcher asked for \emph{\ExampleRedactedRequest} in the
demonstration data. The typed query read
\begin{flushleft}\footnotesize
\code{\ExampleRedactedSpec}
\end{flushleft}
The engine compiled it into one read-only statement, with the two
event types passed as parameters:
\begin{flushleft}\footnotesize
\code{\ExampleRedactedSql}
\end{flushleft}
The gateway released \ExampleRedactedReleased{} of
\ExampleRedactedRegions{} regions. Each mean is the rounded sum divided
by the rounded count. The last column counts purchases, while the
checks on group size and dominance count the people who made them.
\begin{center}
\begin{tabular}{@{}lrr@{}}
\toprule
Region & Mean spend (\pounds) & Purchases (rounded)\\
\midrule
\ExampleRedactedRows
\bottomrule
\end{tabular}
\end{center}
The status was \code{\ExampleRedactedStatus}. The labels
\code{\ExampleRedactedFindings} gave reasons for withholding results
without naming the missing regions or giving any count.
\end{examplebox}

\subsection{The auditor checks combinations of answers}
\label{sec:history}

Deciding whether to answer a new query in light of earlier answers
is known as \term{online query auditing}~\cite{kenthapadi2005,nabar2006}.
In \sys{safeTE}, the \term{session auditor} checks the proposed cells
against earlier releases to the same researcher, across logins and
restarts.
It first compares groups in pairs, since a difference involving
only a few people can reveal their contributions. The fourth request
in Figure~\ref{fig:four} passes this pairwise check because its group
differs from each earlier group by many people.

One way to audit sums is to check what a researcher could learn
from linear combinations of them~\cite{chin1982}. We call our
version the \term{rank audit}. Could the researcher add or subtract
multiples of the totals to cancel out everyone except a small group?
The auditor records which rows contribute to each total.
In the tracker, the fourth total would
complete a calculation that isolates one person, so the auditor
can refuse on the basis of group membership alone. The gateway
also refuses if the search reaches its work limit before the
auditor can decide.

Rounding may leave considerable uncertainty even when such a
calculation exists. Conversely, several answers can narrow a value
to a small range without fixing it exactly. For counts on supported
views the gateway therefore also asks for evidence of how many group
sizes would remain possible if it released the table. We explain that
check in Section~\ref{sec:sizes}.

\subsection{Only checked results leave the gateway}
\label{sec:release}

After the checks, the researcher may receive a full table, a partial
table or a refusal.
Short labels explain why cells were withheld without naming the
missing categories or giving counts (Box~\ref{box:request}).
The gateway fits statistical models only from checked tables.

When a refusal depends on the data, the gateway sends a fixed
message but records the reason in the operator's audit log. The
log links every request and decision, including refusals and errors,
with keyed hashes. We describe these safeguards in
Section~\ref{sec:safeguards}.

\section{Checking what the next answer reveals}
\label{sec:checking}
\label{sec:methods}

One way to assess what a researcher could learn is to ask which
datasets could have produced the same replies~\cite{kenthapadi2005,nabar2006}.
Before releasing counts from a table with one row per person, the
gateway asks which group sizes fit the counts and blanks in both
the proposed table and earlier replies. Could a small
group contain three people? Could it contain four?
To show that both are possible, the gateway looks for two versions
of the data that fit those counts and blanks, one with three people
in the group and one with four.

In their survey of certifying algorithms, \citet{mcconnell2011} use
both \term{witness} and \term{certificate} for evidence that a
separate program can check. Here we call one version of the data
a witness because it shows that a particular value is possible.
We call the collection of witnesses for all the protected groups
a certificate.

For counts, a separate program, the \term{verifier}, checks that
each witness fits the counts and blanks and that the certificate
shows at least \MinSizes{} possible sizes for each small group.

If this and the other checks pass, the gateway releases the table.
Otherwise it can withhold cells and try again or refuse the
request. The certificate stays inside the TRE.

We used the same reasoning to study spending after the gateway had
answered. This second check had no effect on what the researcher
saw. It let us measure how much difference the refusal in
Figure~\ref{fig:four} made.

\subsection{What does a witness show?}
\label{sec:definition}
\label{sec:certificate}

Consider the one person who belongs to both the age band and the
region in Figure~\ref{fig:four}. Could that person have spent
\ExampleTrackerChange{} more without the researcher knowing?
Simply adding \ExampleTrackerChange{} to the person's spending
would change the total for the whole study. But we can offset
that increase by changing what other people spent. Box~\ref{box:tracker}
shows how to keep all three published totals the same.

\begin{examplebox}[unbreakable,label=box:tracker]{Two datasets, the same replies}
We copied the synthetic data and changed the totals for the four
groups in Figure~\ref{fig:four}. The age band is \ExampleTrackerAge{}
and the region is the \ExampleTrackerRegion{}.
\begin{center}
\begin{tabular}{@{}lrr@{}}
\toprule
& In the age band & Outside the age band\\
\midrule
In the region & $x$ gains \ExampleTrackerChange & $r$ loses \ExampleTrackerChange\\
Outside the region & $a$ loses \ExampleTrackerChange & $n$ gains \ExampleTrackerChange\\
\bottomrule
\end{tabular}
\end{center}
The changes cancel in all three totals the gateway released. The
fourth total, for people in neither group ($n$), rises by
\ExampleTrackerChange{}.
Repeating the four requests gave the same rounded totals and
counts, and both times the last reply read
\textquotedblleft\ExampleTrackerLastMessage\textquotedblright.
\end{examplebox}

The original data and the altered copy are two witnesses. Both give
the same replies, so the researcher cannot tell from the replies
alone which dataset we used.

Had the gateway released the fourth total, the researcher could
have combined the four sums to narrow this person's spending to a
range at most \ExampleTrackerBound{} wide, even allowing for rounding.
With the refusal, the two witnesses show that the range is at
least \ExampleTrackerChange{} wide.

\subsection{How many group sizes remain possible?}
\label{sec:sizes}

For the count check, we assume the researcher knows which combinations
of public attributes occur in the data. They know, for instance,
that at least one person in a region belongs to a particular age
band. They want to know how many. We call all the people who share
the same combination of public attributes a \term{block}. This
grouping also appears in work on $\ell$-diversity, where the
question is how varied the sensitive values are within each
block~\cite{machanavajjhala2006}. Here we protect the size of the block.

The rule applies to each block of fewer than \MinCellSize{} people.
Each witness assigns a size to \emph{every} block, so a change
that works for the regional totals must also work for any earlier
table by age. Two blocks could exchange people while their combined
size stayed fixed. The gateway therefore checks the combined size
too whenever the pair contains fewer than \MinCellSize{} people.

Even a blank can reveal important information. Suppose a cell covers
\ExampleBlankBlocks{} blocks and a blank means that the cell
contains fewer than \MinCellSize{} people. The other
\ExampleBlankOthers{} blocks need at least one person each, so
any one block can contain at most \ExampleBlankMax{}. The gateway
raises the threshold for this cell to \ExampleBlankBound{}. A
blank can now accommodate a block of up to \MinSizes{} people,
with one in each of the others. The gateway still has to check
which of those sizes fit the earlier replies.

\subsection{How far apart could two spending amounts be?}
\label{sec:totals}

For group sizes we counted how many possibilities remained. For
spending and other measured quantities, the distance between possible
values also matters. Suppose the replies leave a hundred possible
amounts for one person, each a penny from the next. The researcher
would still know what that person spent to within a pound. We
therefore ask how far apart two possible amounts can be.

In work on cell suppression, \term{sliding protection} requires a
minimum width for the range of possible values~\cite{massell2005}.
We applied the same idea to spending across a history of replies.
We call the required gap between two possible amounts the
\term{margin}. The custodian can set it as a fixed sum or a share
of the true amount.
For example, a margin of \FrontierRelativePct{} for a person who spent
\FrontierTraceSpend{} requires two possible amounts at least
\TraceRelativeLabel{} apart. We tested both kinds of margin. We did so
after release, so this check played no part in what the gateway decided.

To test a margin we looked for two witnesses. Both keep the same people
in the same groups and fit all the replies, but they give the person
different amounts. If the amounts differ by at least the margin, we say
that the margin is met for that person.

A pair of witnesses for one person does not cover everyone. In
Box~\ref{box:tracker} the person's spending ($x$) rises by
\ExampleTrackerChange{} and spending by the rest of the age band ($a$)
falls by the same amount. The total for the age band is the same in both
witnesses, so this pair cannot show that the band's total is uncertain.
We therefore looked for a pair for each person and for each small group
the requests could distinguish. We did the same for each combination of
these groups with fewer than \MinCellSize{} people in all (Supplementary
Section~S3).

Each search can end in one of three ways.
\begin{itemize}
\item \textbf{The margin is met.} We found two witnesses at least the
  margin apart.
\item \textbf{The margin cannot be met.} We call this a
  \term{shortfall}. The replies confine the amount to a range narrower
  than the margin, so no two possible amounts are far enough apart. For
  example, if the replies show that someone spent less than
  \FrontierTraceRoom{}, they rule out a margin of \FrontierFixedNext{}.
\item \textbf{The question stays open.} We found no such pair, but the
  range is wide enough that one might exist.
\end{itemize}
Section~\ref{sec:frontier} follows one person to a shortfall.

\subsection{How did we check the argument?}
\label{sec:observes}

Our argument has three steps. First, each witness
would have produced every reply the researcher has seen. Second, the
witnesses between them show enough different group sizes, or two spending
amounts far enough apart. Third, a researcher who knows only the replies
therefore cannot tell which value is true.

We used two formal methods to check this reasoning. The first was
\emph{Lean}, a program that checks each step of a mathematical
proof~\cite{moura2021lean}. We used it to ask what follows when the
verifier accepts a certificate. For example, given an
accurate record of the groups, counts and blanks, we proved that
each small block and each small pair then has at least
\MinSizes{} possible sizes. The proof holds however the search
found the witnesses.

The second was \emph{Alloy}, which searches a small model for a
counterexample~\cite{jackson2012alloy}. We used it to ask where a rule
might fail. Could several totals isolate one person even though every
pair of totals passed the checks? We ran the search with and without
the rank audit (Section~\ref{sec:history}). The answer holds only
within the limits we set on the size of the model.

The first step also depends on the record of replies being complete.
Box~\ref{box:layers} explains how we tested that.

\begin{examplebox}[unbreakable,label=box:layers]{Would the gateway give the same replies?}
Suppose a witness fits every number in the verifier's record,
but the record leaves out a table the researcher saw. That table
could rule out the witness. To check for mistakes of this kind,
we rebuilt datasets from witnesses and sent the requests through
a fresh copy of the gateway in the original order. This is a
\term{replay}, a way of testing a service with recorded
sessions~\cite{elbaum2005}. At each step we compared
the tables, messages, status and visible reasons for withholding
results.
\end{examplebox}

More details about formal methods, the replay and the verification of
the certificate are in Supplementary Section~S3.

\newpage %
\section{Results}
\label{sec:results}

\subsection{Could a researcher isolate one person?}
\label{sec:established}

In the tracker example (Section~\ref{sec:problem}), the gateway
refused the fourth total. Would checking each pair of answers
have been enough? In a model with only pairwise checks, Alloy
found a combination of answers that isolated one person. With
the rank audit in place, Alloy found no such combination within
the bounds of the model.

Box~\ref{box:tracker} shows how much uncertainty the refusal preserved
about one person's spending. We then checked all \DemoPeople{} people
in the tracker example and all the small groups covered by the rule. For each we
found two possible totals at least \FrontierGridHigh{} apart.
When we replayed the requests (Box~\ref{box:layers}), each witness
reproduced the replies up to the point at which we used it.

We also tried \nRedteamAttacks{} attacks on synthetic data.
The gateway refused the final request in \nAttacksDeniedOn{}
and returned a partial table in the other \nAttacksRedactedOn{}.
An independent checker examined every release for small groups,
dominant contributors, unexpected values and combinations that
isolated a protected group. It found no disclosures. With the
gateway switched off, a separate check of the raw output found
disclosures in \nRedteamLeakOff{} of the \nRedteamScenarios{}
scenarios in the full test set, which also includes \nRedteamBenign{}
ordinary analyses.

\subsection{How often did researchers get an answer?}

Even a large study may include few people who share an age band,
income band and region. How often can researchers get an answer
as they ask for more detail?

For these studies we used a larger synthetic population of
\FrontierHonestPeople{} people.
In \emph{Tables} the researcher asked for counts, means and totals
by every combination of one, two or three attributes drawn from age
band, sex, region, income band and device. In \emph{Strata} the
researcher repeated analyses within subgroups, for example by age
band within a region.

We tried \StrataOrders{} random orders per study. In every run the
gateway answered fewer than half the Tables requests and more than
two thirds of the Strata requests (Table~\ref{tab:histories}).
A partial table still lets researchers compare the regions shown,
but a missing region can prevent the gateway from fitting a model.

\begin{table}[ht]
\centering\small
\caption{\textbf{The gateway answered a larger share of requests in
Strata than in Tables.}
The ranges give the lowest and highest counts across
\StrataOrders{} orders of the same requests. A partial table
counts as an answer.}
\label{tab:histories}
\begin{tabular}{@{}lrrr@{}}
\toprule
Study & Requests per run & Answered & Refused\\
\midrule
Tables & \FrontierHonestRequests & \RunTablesReleased & \RunTablesDenied\\
Strata & \FrontierStrataRequests & \RunStrataReleased & \RunStrataDenied\\
\bottomrule
\end{tabular}
\end{table}

Even when the gateway can fit a model, rounding the figures it
uses can change the conclusion. In a separate test on the
demonstration data, \ProfilePFlipped{} of \ProfilePValues{}
$p$-values crossed the conventional significance threshold.
The gateway refits the model over the range allowed by rounding
and warns the researcher if the conclusion changes. Its
\ProfileWarnings{} warnings included all \ProfilePFlippedWarned{}
cases.

\subsection{Why do refusals occur?}

Most refusals depended on earlier answers. When we sent each request
as a new researcher's first, the gateway answered
\AloneTablesAnswered{} of the \FrontierHonestRequests{} Tables
requests and \AloneStrataAnswered{} of the \FrontierStrataRequests{}
Strata requests.

Suppose earlier answers give spending totals for all but one age
band in a region. The regional total would let the researcher work
out the missing amount by subtraction, up to rounding. If the missing
group is small, the gateway can refuse the regional total even in a
large region. Asking for that total first can mean losing part of the
later breakdown instead.

We repeated Tables with \BroadPeople{} people. We let rare groups
grow with the population and left out the hostile records and
unusually high spending we had planted as tests. In \BroadTablesSizeable{}
of the \FrontierHonestRequests{} requests, every group had at least
\MinCellSize{} people. The gateway answered between
\BroadTablesDrawnMin{} and \BroadTablesDrawnMax{} of these requests
in random order. When we asked for tables with the fewest attributes
first, it answered all \BroadTablesFirst{} in every run but refused
every table that combined three attributes.

In Strata, on the original data, \BroadStrataSizeable{} requests met
the same size threshold in every group. The gateway answered
\BroadStrataDrawnMin{} to \BroadStrataDrawnMax{} of these in random
order and \BroadStrataFirst{} when we asked about the whole population
first. Across all \FrontierStrataRequests{} requests, however, that
change gave fewer answers in every run.

\subsection{How much did the answers reveal?}
\label{sec:frontier}

For counts we compared the gateway's decisions with those of
the verifier written in Lean. The two agreed on all
\CountReaderQuestions{} decisions in \CountReaderHistories{}
recorded histories. In a separate live test of Tables and
Strata, every small group we checked retained at least
\MinSizes{} possible sizes under the assumptions in
Section~\ref{sec:sizes}.

For spending we first asked whether the numbers fixed any
protected value exactly. We used Z3, a program that solves sets
of equations and inequalities~\cite{moura2008z3}, to check
\SmtSessions{} recorded sessions. In the \SmtSessionsReleasing{}
sessions that returned results, Z3 found no protected value that
the researcher could calculate exactly. But learning what someone
spent to within a penny could still reveal too much.

Consider one person who spent \FrontierTraceSpend{} in a year.
In one Tables run, request \FrontierTraceFirstShort{} asked for
total spending by region and income band. The cell containing
this person showed \ExampleTraceCell{}. Allowing for rounding,
the whole group could have spent at most \ExampleTraceCeiling{}.
The gateway would have withheld the total if anyone had
contributed half or more. The researcher could therefore infer
that each person spent less than \FrontierTraceRoom{}.

\begin{figure}[ht]
\centering
\begin{tikzpicture}[x=0.19mm,y=1mm,font=\sffamily\footnotesize,text=wlink,
  every node/.style={inner sep=0pt}, head/.style={font=\sffamily\small\bfseries,anchor=west},
  side/.style={anchor=east}, direct/.style={anchor=west,font=\sffamily\footnotesize\bfseries}]
\node[head] at (-165,54) {A\quad What could this person have spent?};
\draw[wllight,thin] (0,-8) -- (0,12) (0,31) -- (0,45);
\draw[wlred!74,densely dashed] (\TraceOuterPence,-8) -- (\TraceOuterPence,29) (\TraceOuterPence,35) -- (\TraceOuterPence,44);
\node[side] at (-16,44) {Outer interval};
\fill[wlblue!13] (0,42) rectangle (\TraceOuterPence,46);
\draw[wlblue,line width=.7pt] (0,42) -- (0,46) (\TraceOuterPence,42) -- (\TraceOuterPence,46);
\node[direct,wlblue] at (\TraceOuterPence+12,44) {\TraceOuterLabel{} limit};
\node[side] at (-16,33) {Two witnesses};
\draw[wlblue,thick] (\TraceLowPence,33) -- (\TraceHighPence,33);
\foreach \v/\lab in {\TraceLowPence/\TraceLowLabel,\TraceHighPence/\TraceHighLabel}{
  \fill[wlblue] (\v,33) circle[radius=1.1mm];
  \node[below=1.9mm,wlblue] at (\v,33) {\lab};
}
\node[above=1.8mm,wlblue,font=\sffamily\footnotesize\bfseries] at (\TraceGapPence/2,33)
  {Gap of \TraceGapLabel};
\fill[black] (\TraceTruthPence,33) ++(0,1.1) -- ++(6,-1.1) -- ++(-6,-1.1) -- ++(-6,1.1) -- cycle;
\draw[wlink,thin] (\TraceTruthPence,33) -- ++(28,-5) -- ++(12,0)
  node[anchor=west,xshift=1mm] {Actual spend \TraceTruthLabel};
\node[head] at (-165,18) {B\quad How much variation does the rule require?};
\foreach \y/\v/\lab/\tone/\verdict in {
  9/\TraceRelativePence/{\FrontierRelativePct{} of spend}/wlgreen/Met,
  1/\TraceFixedPence/{Fixed \TraceFixedLabel}/wlgreen/Met,
  -7/\TraceNextPence/{Fixed \TraceNextLabel}/wlred/Impossible}{
  \node[side] at (-16,\y) {\lab};
  \fill[\tone] (0,\y-1.45) rectangle (\v,\y+1.45);
  \node[direct,\tone!76!black] at (\v+12,\y) {\verdict};
}
\node[anchor=west] at (53,9) {(\TraceRelativeLabel)};
\draw[wlink!60,thin] (0,-13) -- (\TraceNextPence,-13);
\foreach \v/\lab in {0/\FrontierRangeLow,\TraceFixedPence/\TraceFixedLabel,
  \TraceOuterPence/\TraceOuterLabel,\TraceNextPence/\TraceNextLabel}{
  \draw[wlink!60] (\v,-13) -- ++(0,-1.4) node[below=1mm] {\lab};}
\end{tikzpicture}
\caption{\textbf{The same replies can meet one margin and rule out
another.} In panel A the dots mark two possible amounts for one
person. The shaded interval contains all possible amounts. Panel B
shows the required gaps on the same scale. One person's shortfall
rules out a margin for the whole history.}
\label{fig:width}
\end{figure}
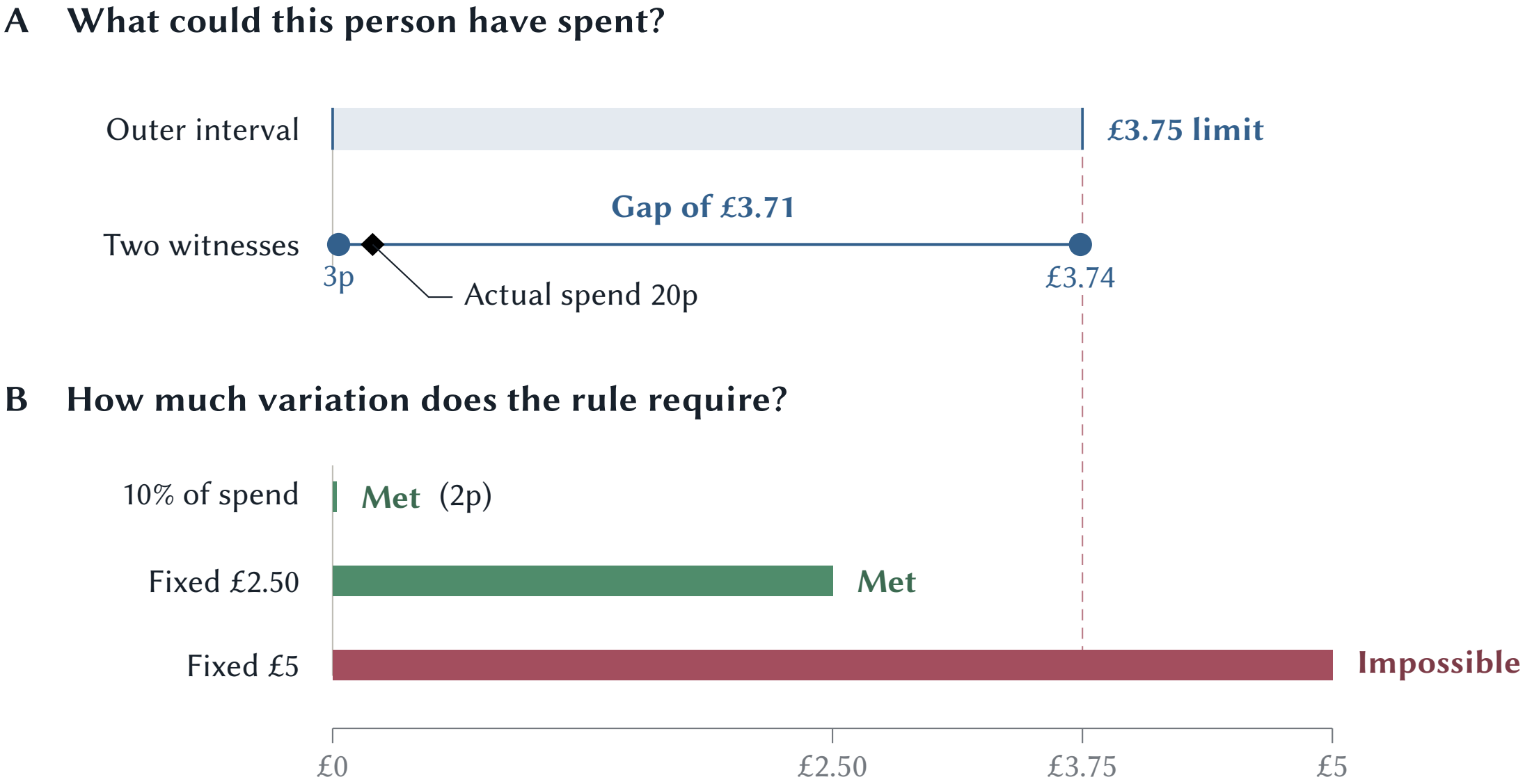

That single reply rules out a fixed margin of \FrontierFixedNext{}.
Yet the witnesses we found put this person's spending at
\TraceLowLabel{} in one dataset and \TraceHighLabel{} in another.
The gap of \TraceGapLabel{} easily meets the \TraceRelativeLabel{}
required by the relative rule (Figure~\ref{fig:width}).

Across the Tables runs, a fixed margin of
\FrontierFixedEverywhere{} held throughout. Raising it to
\FrontierFixedNext{} produced a shortfall in every run. Depending
on the order, the first shortfall came as early as request
\FrontierFixedFirstFailLow{} or as late as request
\FrontierFixedFirstFailHigh{}.

The \FrontierRelativePct{} rule held for every protected person
and group before the first request and after every reply in both
studies. For Strata we needed a follow-up check to account for
cells that were blank in one table and visible in another, and
for amounts exactly on a rounding boundary. Supplementary
Section~S3 gives the full results and the replay samples.

\subsection{Computational cost}
\label{sec:evaluation}

How long would a researcher need to wait for an answer? We ran a synthetic
study of \PopScaleCPeople{} people on a desktop computer with
\PopScaleCpus{} processor threads. The gateway released results for all
\PopScaleChecks{} planned analyses. The median time for the whole study
was \PopScaleCOnSeconds{} seconds with the group size check and
\PopScaleCOffSeconds{} seconds without it. With the check in place,
memory use peaked at about \PopScaleCMemoryGB{}\,GB. Supplementary
Section~S1 shows how time and memory varied with population.

The length of the release history also mattered. After
\LineageReleases{} releases to one researcher, the slowest
new request took \LineageOwnSeconds{} seconds. After a restart,
the first check across researchers took up to
\LineageSharedFirstSeconds{} seconds. This exceeded the live deadline
of \ResponseCeilingS{} seconds.

\subsection{Parallelization}

The spending check ran after release. Could it run while a
researcher waited? After all \FrontierHonestRequests{} requests
in one Tables run, checking a certificate took \CostVerifyFinal{}
seconds. Finding the witnesses took \CostFullMinutes{} minutes
on one core of a university computing cluster. Even reusing witnesses from the previous check, the
search took \CostReuseMinutes{} minutes (Supplementary Section~S3).

However, the algorithm we use here is highly amenable to parallelization. Much of the
work is a series of separate searches, each looking for a different
spending total for one person or group, and these can run in parallel.
We divided them among several copies of the program, called workers. To
measure the saving, we took the first \WorkerRequests{} requests of the
same Tables run. This gave us a shorter search that we could repeat on
the desktop computer, changing only the number of workers.

\begin{figure}[ht]
\centering
\begin{tikzpicture}[x=1mm,y=1mm,font=\sffamily\footnotesize,text=wlink,
  every node/.style={inner sep=0pt}]
\pgfmathsetmacro{\scaleX}{85/max(\WorkerOneMax,\WorkerManyMax,\WorkerMostMax)}
\draw[wllight] (0,-5) -- (0,29);
\foreach \y/\labeltext/\tone/\low/\mid/\high in {
  24/{One worker}/wlblue/\WorkerOneMin/\WorkerOneMedian/\WorkerOneMax,
  12/{\WorkerCount{} workers}/wlgreen!75!black/\WorkerManyMin/\WorkerManyMedian/\WorkerManyMax,
  0/{\WorkerCountMost{} workers}/wlgreen!75!black/\WorkerMostMin/\WorkerMostMedian/\WorkerMostMax}{
  \node[anchor=east] at (-3,\y) {\labeltext};
  \fill[\tone!45] (0,\y-3.3) rectangle (\mid*\scaleX,\y+3.3);
  \draw[\tone,line width=1pt] (\mid*\scaleX,\y-3.3) -- (\mid*\scaleX,\y+3.3);
  \draw[wlink,line width=.6pt] (\low*\scaleX,\y) -- (\high*\scaleX,\y)
     (\low*\scaleX,\y-1.4) -- (\low*\scaleX,\y+1.4)
     (\high*\scaleX,\y-1.4) -- (\high*\scaleX,\y+1.4);
  \node[anchor=west,text=\tone,font=\sffamily\small\bfseries]
    at (\high*\scaleX+3,\y) {\mid{} s};
}
\end{tikzpicture}
\caption{\textbf{Time to find the same spending certificate.}
Each bar shows the median of \WorkerRepeats{} searches after
\WorkerRequests{} requests. The thin lines span the fastest and
slowest times. Times include starting and stopping the workers.
Verification took a further \WorkerVerify{} seconds at the median.}
\label{fig:cost}
\end{figure}
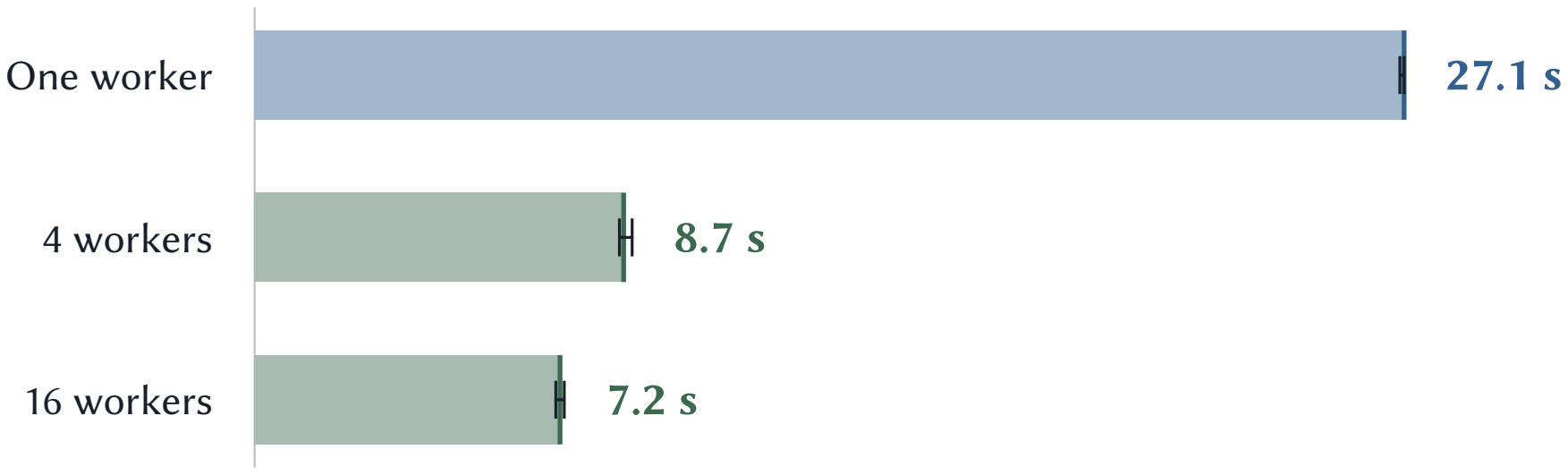

With one worker the median search took \WorkerOneMedian{}
seconds. With \WorkerCount{} it took \WorkerManyMedian{} seconds,
a speedup of \WorkerSpeedup{} times (Figure~\ref{fig:cost}). With
\WorkerCountMost{} it took \WorkerMostMedian{} seconds, a speedup of
\WorkerSpeedupMost{} times. The gain levels off for two reasons. The
program starts its workers one at a time, which took
\WorkerStartMost{} seconds for \WorkerCountMost{}. Each search for a
witness also ran more slowly when \WorkerCountMost{} workers shared one
processor. The workers start only once, so that cost should matter
less in a longer search.

Every run started without saved witnesses and produced the
same certificate. How much time several workers would save over the
full \FrontierHonestRequests{} requests remains open but we suspect that
algorithmic advances could reduce the search time to the order of tens of seconds
even for relatively long histories, allowing near-real-time operation. 

\section{Keeping the history complete and the reply limited}
\label{sec:safeguards}

The checks work only if the history is complete and the reply gives
nothing else away. Even the time it takes to refuse a request can give
clues to the size of a group. Supplementary Section~S2 explains
the limits of the safeguards we describe below.

\subsection{Persistent research history is critical}

A researcher must come through an approved network route and identify
themselves through a trusted proxy or a registered security key.
The gateway checks the address it sees, ignoring forwarding headers
the caller could supply. Replacing a key preserves the history and
the remaining budget.

To ensure that each decision takes account of the previous one,
the service handles requests one at a time and refuses to start
if another process is using the same audit database. Each log entry carries
a keyed hash of its contents and the preceding entry. To detect loss
of the latest entries, the operator keeps an independent record of
the latest hash off the host, as well as the key. Within their
bounds, Alloy models check that the history and budget survive a
restart and that a concurrent release cannot escape the next check.

The main check follows one researcher, but a separate ledger
also lets the gateway check for combinations across researchers.
By default the gateway allows the release and flags the combination
for the custodian to review. The operator can instead require the
gateway to hold the release for review or refuse it. These checks
give no general guarantee when researchers pool answers or use
other services.

\subsection{Refusals and response times can also reveal information}

The gateway uses public categories and rounded counts to order rows
and choose extra cells to withhold. For refusals and errors that
depend on the data, it sends a fixed message and records the reason
in the private audit log. The researcher still knows the gateway
refused, but a refusal based on earlier answers need not mean that
a group was too small. When a blank does give a clue to group size,
the size check takes that into account.

\paragraph{Budgets for work and for probes.} Each access has a
budget of \QueryBudget{} aggregate operations by default, including
refused work. That is meant to cover one piece of work, such as an
extended visit to a SafePod. We call a request
that passes the cell rules but fails a history check a
\term{probe}. After \ProbeLimit{}
distinct probes the budget closes until the custodian extends it.
Together the two limits cap the number of distinct sequences of
releases and probes. That bounds what the pattern of refusals could
encode over the life of an access at about \RefusalBitsTotal{} bits,
\[
 \log_2 \sum_{k=0}^{\ProbeLimit} \binom{\QueryBudgetMath}{k}.
\]
An attacker may learn much less.

\paragraph{Response times.} To limit timing attacks, the gateway
waits at least \ResponseQuantumMs{}\,ms before replying to a single
query. It adds a random delay to the processing time and rounds
up to the next multiple of \ResponseQuantumMs{}\,ms. If the query
is still running after \ResponseCeilingS{} seconds, the gateway
sends a refusal.

\section{Discussion}
\label{sec:discussion}
We have described a system that allows researchers to explore 
sensitive data safely and efficiently without direct access to the underlying records.
The system checks each request and its answer against a set of
rules. We proved key rules in Lean and used Alloy to search small
models for ways around them. The rules cover a range of statistical
analyses, including counts, means, totals and correlations. These can, of course, be combined to support
more complex analyses including regression and analysis of variance.

The heart of the system is an underlying set of disclosure rules. 
Our tests on synthetic data show that \sys{safeTE} can automate
disclosure checks for a range of statistical analyses and return
results in real time. Disclosure checking is a continuing responsibility that 
requires the system to track information releases for each user across time
(Section~\ref{sec:history}). Box~\ref{box:tracker} shows why this matters.
One person's spending differed by \ExampleTrackerChange{} between the two
datasets, yet the researcher received identical replies. Releasing the
fourth total would have narrowed the range of possible amounts to at
most \ExampleTrackerBound{}, whether the researcher asked for it minutes
or months later. Before each release, the gateway therefore reassesses what
the researcher could learn by combining the proposed answer with
all the earlier replies~\cite{nabar2006,sdcadmin2026}.

\subsection{Enabling a safe, real-time analysis pipeline}
\label{sec:permits}

We envisage the first use of \sys{safeTE} as being a tool available 
within a TRE (reached through a SafePod, for example) to support a research team working
with a single data holder and an existing research cohort. 
Consider again the time between hospital discharge 
and a follow-up visit described in the introduction.
During a visit to a SafePod, a team could compare waiting times across regions using the hospital
database. If the team found a difference, it could ask straight away
whether the same pattern held among patients of similar ages.

The gateway could also help researchers plan a study. They could ask
how many patients in each region have a recorded follow-up visit.
Are there enough patients to compare regions, or would a national
study be more useful?

Statistical disclosure control is `baked in' to \sys{safeTE}: every
answer has passed the checks before the researcher sees it. This could
reduce the need for a separate review before researchers use their
results. In services such as OpenSAFELY, trained checkers review the
files before release~\cite{opensafelyreview}. Each TRE would decide
which results still need that review.

For the staff of a TRE, automating routine checks could leave more
time to review unfamiliar analyses and advise researchers on the use
of the data. How much time this would save in practice remains an
open question. We measured how long the gateway took to answer
individual questions on synthetic data, but a trial within a TRE
could measure how long a team takes to complete a study and how
often it needs help from an output checker.

\subsection{The role of the data controller}
\label{sec:safe-queries}

In our example the data custodian or data controller decides which analyses to 
offer and sets the rules
for sharing the results.

Like earlier remote analysis services~\cite{gomatam2005,sparks2008,gaye2014},
\sys{safeTE} offers a limited set of underlying statistical operations. It
differs from DataSHIELD specifically in three ways. 

First, the gateway checks
combinations of answers before release. For example, each total in
Figure~\ref{fig:four} covers hundreds of people and passes a check on
its own. The gateway refuses the fourth request in this example because, together with the
first three, it would isolate one person~\cite{denning1979,chin1982}.
DataSHIELD guards against such combinations in other ways. By default
it disables functions used in known attacks, the custodian can search
its logs afterwards, and its developers recommend data access
agreements that forbid attempts to identify anyone~\cite{avraam2025}.

Second, for counts on supported views the gateway must find evidence
that several group sizes would remain possible, rather than only
compare each cell with a threshold (Section~\ref{sec:sizes}). 

Third, key rules are proved in Lean, and Alloy models test how the rules work together.
The proofs show that these rules follow from the assumptions we state. The Alloy
results hold only within the limits we set on the size of each model.

These checks depend on a narrower request. DataSHIELD lets researchers
build new variables and subsets on the server and pool an analysis
across several studies without moving their
records~\cite{gaye2014,avraam2025}. But this flexibility comes with a risk. 
For example, one published attack leveraged the
ability to build known variables on the server and then
combined means and covariances to rebuild individual
values~\cite{huth2023}. A \sys{safeTE} request names only a dataset, a
measure, a grouping and filters, so the gateway always knows which
records contributed to each answer. The price is flexibility. The
gateway serves a single data holder, and analyses that require
researchers to write their own code would still need a separate route
for review. We note, however, that many common analyses, including
regression and analysis of variance, can be expressed in terms of the
operations supported by \sys{safeTE} and that the system 
could be extended to support additional operations.

A custodian could also use \sys{safeTE} to assess a proposed service before
opening it to researchers. For example, would reporting results
for broader age bands give patients more protection while still
allowing researchers to make the comparisons they need? A trial could help
the custodian choose which questions to allow and which to refer for
individual review.

\paragraph{Limits of the evidence.}
\label{sec:limits}
The formal proofs cover selected rules under stated assumptions.
For example, the gateway checks before release that a table of
counts leaves several possible sizes for a small group, whereas
we assessed uncertainty in spending only after release. Because we
checked these facts separately, we still do not know how much a
researcher could learn by combining them. We are rapidly extending the proofs
and models to cover more rules, alone and in combination. We are also
working to speed up the search for evidence about spending, which took
\CostFullMinutes{} minutes on one core at the end of a long series of
requests. The checks made before release are much faster. In
Supplementary Section~S1 the slowest request took
\PopScaleESlowestSeconds{} seconds in a synthetic study of
\PopScaleEPeople{} people.

Some risks lie outside the gateway. Researchers who agree to pool
their answers pose a separate problem, as they would for any service
that gives results to more than one person. Like the physical security
of the building, this is a matter for the custodian, who decides whom to
approve and on what terms. The checks on each researcher still hold, and
the gateway can flag combinations across researchers for review
(Section~\ref{sec:safeguards}). 

Other limits concern the answers themselves. Even membership of a study can be
sensitive~\cite{homer2008,dwork2017}, and a refusal can itself give a
clue~\cite{kenthapadi2005}.

Like differential privacy, our approach takes account of successive
releases of information. The gateway checks what a researcher could
deduce by combining answers and withholds results that would breach
the disclosure rules. This allows us to report rounded statistics
without adding random noise, although it does not provide the formal
guarantee of differential privacy~\cite{dwork2006,desfontaines2019}.

As with any system for sharing sensitive data, the controller should
keep the safeguards under review as new data and methods become
available~\cite{icoanon2025}. Use with real records would require
independent review.

\subsection{Remote access}

Because \sys{safeTE} checks every answer before release, it is well
placed to form the basis of a remote or automated statistical analysis
system. This could be particularly useful for generating statistical
summaries of sensitive data in real time, for example, to support a
clinical trial or to provide a rapid response to an emerging public
health threat. With the custodian's approval, researchers could also use
their own automated tools to query the data. Those tools could send only
typed queries, which the gateway would check like any other request.

Ultimately these tools may include AI agents that compose typed queries
and send them to a remote system one after another. The gateway would
check each request and its answer against the history of releases, so
the protection would not depend on the agent behaving well. The limits
described above would still apply.

Our \href{https://demo.wadelab.net}{web demonstration} illustrates this.
A researcher can submit a question in ordinary language (for example,
``Is there an effect of [variable] on [outcome]?'') and a language model
can translate it into a set of statistical requests. The same model can
then write a summary of the released results, with the evidence for each
claim. We will report how capable and trustworthy such AI assistants are
in a follow-up paper.

The aim is to give researchers time to explore a finding while it
can still inform a decision, wherever they are working.

\section{Reproducibility}
\label{sec:repro}

We generated Box~\ref{box:tracker} from two runs of the gateway on
synthetic records. We also regenerated the table behind
Figure~\ref{fig:width} and checked its problem identifier against
the saved study. Figure~\ref{fig:width} and the cluster timings
use the record at \code{\FrontierCommit}. For Figure~\ref{fig:cost}
we repeated the search on one machine (Supplementary Section~S3).
The Strata follow-up and exhaustive
small cases use the \StrataVersion{} reader. The comparison of
rounded fits, live workload and long-history timings use versions
\ModelCostsVersion{}, \HonestVersion{} and \LineageVersion{}
respectively. We sent each request alone, and the broadest tables
first, on version \AloneVersion{}. Supplementary Section~S2 describes the safeguards.
Section~S3 gives the proofs, assumptions and checks against the
recorded runs.

\section*{Declarations}
\label{sec:declarations}

\paragraph{Data and code availability.} The evaluation uses synthetic
data. A public companion repository
(\url{https://github.com/wadelab/safe-tre-agent-public}) holds the
recorded results, the measurements behind them, a plain-language
account of the security layers, and a link to the live demonstration on
synthetic data (\url{https://demo.wadelab.net}). The source repository, which contains the software,
specification, attack collections, proofs, formal models, and
measurement scripts, is not public at present. It is available on
request to reviewers and to data custodians assessing the system.

\paragraph{Software version of record.} The paper describes
\sys{safeTE} \SafeTreVersion{} at commit \code{\BuildCommit} of the
source repository.

\paragraph{Ethics.} The evaluation processed only synthetic data, so
it did not require human-subjects approval. Use with real data would
require independent review and the data holder's own disclosure policy.

\paragraph{Funding.} No funding to declare.

\paragraph{Competing interests.} The author declares no competing
interests.

\paragraph{Author contributions.} Alex R. Wade directed the design and decisions and contributed the conceptualization,
methodology, software, formal analysis, investigation, and writing
(CRediT roles).

\paragraph{Acknowledgments.} AI coding agents assisted with
implementation, attacks, synthetic data generation, measurements,
figure preparation and drafting.

\bibliographystyle{plainnat}
\bibliography{references}

\begin{thebibliography}{39}
\providecommand{\natexlab}[1]{#1}
\providecommand{\url}[1]{\texttt{#1}}
\expandafter\ifx\csname urlstyle\endcsname\relax
  \providecommand{\doi}[1]{doi: #1}\else
  \providecommand{\doi}{doi: \begingroup \urlstyle{rm}\Url}\fi

\bibitem[Avraam et~al.(2025)Avraam, Wilson, Aguirre~Chan, Banerjee, Bishop,
  Butters, et~al.]{avraam2025}
Demetris Avraam, Rebecca~C. Wilson, Noemi Aguirre~Chan, Soumya Banerjee, Tom
  R.~P. Bishop, Olly Butters, et~al.
\newblock {DataSHIELD}: mitigating disclosure risk in a multi-site federated
  analysis platform.
\newblock \emph{Bioinformatics Advances}, 5\penalty0 (1):\penalty0 vbaf046,
  2025.
\newblock \doi{10.1093/bioadv/vbaf046}.

\bibitem[Chin and {\"O}zsoyo{\u{g}}lu(1982)]{chin1982}
Francis~Y. Chin and G{\"u}ltekin {\"O}zsoyo{\u{g}}lu.
\newblock Auditing and inference control in statistical databases.
\newblock \emph{IEEE Transactions on Software Engineering}, SE-8\penalty0
  (6):\penalty0 574--582, 1982.
\newblock \doi{10.1109/TSE.1982.236161}.

\bibitem[{DataSHIELD}(n.d)]{datashieldchecks}
{DataSHIELD}.
\newblock About {DataSHIELD}.
\newblock \url{https://datashield.org/about/}, n.d.
\newblock Accessed 13 December 2026.

\bibitem[{de Moura} and Bj{\o}rner(2008)]{moura2008z3}
Leonardo {de Moura} and Nikolaj Bj{\o}rner.
\newblock {Z3}: An efficient {SMT} solver.
\newblock In \emph{Tools and Algorithms for the Construction and Analysis of
  Systems (TACAS)}, volume 4963 of \emph{Lecture Notes in Computer Science},
  pages 337--340. Springer, 2008.
\newblock \doi{10.1007/978-3-540-78800-3_24}.

\bibitem[{de Moura} and Ullrich(2021)]{moura2021lean}
Leonardo {de Moura} and Sebastian Ullrich.
\newblock The {Lean} 4 theorem prover and programming language.
\newblock In \emph{Automated Deduction -- CADE 28}, volume 12699 of
  \emph{Lecture Notes in Computer Science}, pages 625--635. Springer, 2021.
\newblock \doi{10.1007/978-3-030-79876-5_37}.

\bibitem[Denning et~al.(1979)Denning, Denning, and Schwartz]{denning1979}
Dorothy~E. Denning, Peter~J. Denning, and Mayer~D. Schwartz.
\newblock The tracker: a threat to statistical database security.
\newblock \emph{ACM Transactions on Database Systems}, 4\penalty0 (1):\penalty0
  76--96, 1979.
\newblock \doi{10.1145/320064.320069}.

\bibitem[Desai et~al.(2016)Desai, Ritchie, and Welpton]{fivesafes}
Tanvi Desai, Felix Ritchie, and Richard Welpton.
\newblock Five {Safes}: designing data access for research.
\newblock Economics Working Paper Series 1601, University of the West of
  England, Bristol, 2016.
\newblock URL \url{https://uwe-repository.worktribe.com/output/914745}.

\bibitem[Desfontaines and Pej{\'o}(2020)]{desfontaines2019}
Damien Desfontaines and Bal{\'a}zs Pej{\'o}.
\newblock {SoK}: Differential privacies.
\newblock \emph{Proceedings on Privacy Enhancing Technologies}, 2020\penalty0
  (2):\penalty0 288--313, 2020.
\newblock \doi{10.2478/popets-2020-0028}.

\bibitem[Dinur and Nissim(2003)]{dinur2003}
Irit Dinur and Kobbi Nissim.
\newblock Revealing information while preserving privacy.
\newblock In \emph{Proceedings of the 22nd ACM SIGMOD-SIGACT-SIGART Symposium
  on Principles of Database Systems (PODS)}, pages 202--210, 2003.
\newblock \doi{10.1145/773153.773173}.

\bibitem[Dwork et~al.(2006)Dwork, McSherry, Nissim, and Smith]{dwork2006}
Cynthia Dwork, Frank McSherry, Kobbi Nissim, and Adam Smith.
\newblock Calibrating noise to sensitivity in private data analysis.
\newblock In \emph{Theory of Cryptography Conference (TCC)}, pages 265--284,
  2006.
\newblock \doi{10.1007/11681878_14}.

\bibitem[Dwork et~al.(2017)Dwork, Smith, Steinke, and Ullman]{dwork2017}
Cynthia Dwork, Adam Smith, Thomas Steinke, and Jonathan Ullman.
\newblock Exposed! {A} survey of attacks on private data.
\newblock \emph{Annual Review of Statistics and Its Application}, 4:\penalty0
  61--84, 2017.
\newblock \doi{10.1146/annurev-statistics-060116-054123}.

\bibitem[Elbaum et~al.(2005)Elbaum, Rothermel, Karre, and Fisher]{elbaum2005}
Sebastian Elbaum, Gregg Rothermel, Srikanth Karre, and Marc Fisher, II.
\newblock Leveraging user-session data to support {Web} application testing.
\newblock \emph{IEEE Transactions on Software Engineering}, 31\penalty0
  (3):\penalty0 187--202, 2005.
\newblock \doi{10.1109/TSE.2005.36}.

\bibitem[Fischetti and Salazar(2001)]{fischetti2001}
Matteo Fischetti and Juan~Jos{\'e} Salazar.
\newblock Solving the cell suppression problem on tabular data with linear
  constraints.
\newblock \emph{Management Science}, 47\penalty0 (7):\penalty0 1008--1027,
  2001.
\newblock \doi{10.1287/mnsc.47.7.1008.9805}.

\bibitem[Gaye et~al.(2014)Gaye, Marcon, Isaeva, LaFlamme, Turner, Jones,
  Minion, Boyd, et~al.]{gaye2014}
Amadou Gaye, Yannick Marcon, Julia Isaeva, Philippe LaFlamme, Andrew Turner,
  Elinor~M. Jones, Joel Minion, Andrew~W. Boyd, et~al.
\newblock {DataSHIELD}: taking the analysis to the data, not the data to the
  analysis.
\newblock \emph{International Journal of Epidemiology}, 43\penalty0
  (6):\penalty0 1929--1944, 2014.
\newblock \doi{10.1093/ije/dyu188}.

\bibitem[Gomatam et~al.(2005)Gomatam, Karr, Reiter, and Sanil]{gomatam2005}
Shanti Gomatam, Alan~F. Karr, Jerome~P. Reiter, and Ashish~P. Sanil.
\newblock Data dissemination and disclosure limitation in a world without
  microdata: a risk--utility framework for remote access analysis servers.
\newblock \emph{Statistical Science}, 20\penalty0 (2):\penalty0 163--177, 2005.
\newblock \doi{10.1214/088342305000000043}.

\bibitem[Homer et~al.(2008)Homer, Szelinger, Redman, Duggan, Tembe, Muehling,
  Pearson, Stephan, Nelson, and Craig]{homer2008}
Nils Homer, Szabolcs Szelinger, Margot Redman, David Duggan, Waibhav Tembe,
  Jill Muehling, John~V. Pearson, Dietrich~A. Stephan, Stanley~F. Nelson, and
  David~W. Craig.
\newblock Resolving individuals contributing trace amounts of {DNA} to highly
  complex mixtures using high-density {SNP} genotyping microarrays.
\newblock \emph{PLoS Genetics}, 4\penalty0 (8):\penalty0 e1000167, 2008.
\newblock \doi{10.1371/journal.pgen.1000167}.

\bibitem[Hundepool et~al.(2012)Hundepool, Domingo-Ferrer, Franconi, Giessing,
  Schulte~Nordholt, Spicer, and de~Wolf]{hundepool2012}
Anco Hundepool, Josep Domingo-Ferrer, Luisa Franconi, Sarah Giessing, Eric
  Schulte~Nordholt, Keith Spicer, and Peter-Paul de~Wolf.
\newblock \emph{Statistical Disclosure Control}.
\newblock Wiley, Chichester, 2012.
\newblock \doi{10.1002/9781118348239}.

\bibitem[Huth et~al.(2023)Huth, Arruda, Gusinow, Contento, Tacconelli, and
  Hasenauer]{huth2023}
Manuel Huth, Jonas Arruda, Roy Gusinow, Lorenzo Contento, Evelina Tacconelli,
  and Jan Hasenauer.
\newblock Accessibility of covariance information creates vulnerability in
  {Federated Learning} frameworks.
\newblock \emph{Bioinformatics}, 39\penalty0 (9):\penalty0 btad531, 2023.
\newblock \doi{10.1093/bioinformatics/btad531}.

\bibitem[{Information Commissioner's Office}(n.d)]{icoanon2025}
{Information Commissioner's Office}.
\newblock How do we ensure anonymisation is effective?
\newblock
  \url{https://ico.org.uk/for-organisations/uk-gdpr-guidance-and-resources/data-sharing/anonymisation/how-do-we-ensure-anonymisation-is-effective/},
  n.d.
\newblock Accessed 15 December 2026.

\bibitem[Jackson(2012)]{jackson2012alloy}
Daniel Jackson.
\newblock \emph{Software Abstractions: Logic, Language, and Analysis}.
\newblock MIT Press, Cambridge, MA, revised edition, 2012.

\bibitem[Kavianpour et~al.(2022)Kavianpour, Sutherland, Mansouri-Benssassi,
  Coull, and Jefferson]{kavianpour2022}
Sanaz Kavianpour, James Sutherland, Esma Mansouri-Benssassi, Natalie Coull, and
  Emily Jefferson.
\newblock Next-generation capabilities in trusted research environments:
  interview study.
\newblock \emph{Journal of Medical Internet Research}, 24\penalty0
  (9):\penalty0 e33720, 2022.
\newblock \doi{10.2196/33720}.

\bibitem[Kenthapadi et~al.(2005)Kenthapadi, Mishra, and Nissim]{kenthapadi2005}
Krishnaram Kenthapadi, Nina Mishra, and Kobbi Nissim.
\newblock Simulatable auditing.
\newblock In \emph{Proceedings of the 24th ACM SIGMOD-SIGACT-SIGART Symposium
  on Principles of Database Systems (PODS)}, pages 118--127, 2005.
\newblock \doi{10.1145/1065167.1065183}.

\bibitem[Loftus et~al.(2022)Loftus, Ruppert, Shickel, Ozrazgat-Baslanti, Balch,
  Efron, Upchurch, Rashidi, Tignanelli, Bian, and Bihorac]{loftus2022}
Tyler~J. Loftus, Matthew~M. Ruppert, Benjamin Shickel, Tezcan
  Ozrazgat-Baslanti, Jeremy~A. Balch, Philip~A. Efron, Gilbert~R. Upchurch,
  Parisa Rashidi, Christopher Tignanelli, Jiang Bian, and Azra Bihorac.
\newblock Federated learning for preserving data privacy in collaborative
  healthcare research.
\newblock \emph{Digital Health}, 8:\penalty0 20552076221134455, 2022.
\newblock \doi{10.1177/20552076221134455}.

\bibitem[Machanavajjhala et~al.(2006)Machanavajjhala, Gehrke, Kifer, and
  Venkitasubramaniam]{machanavajjhala2006}
Ashwin Machanavajjhala, Johannes Gehrke, Daniel Kifer, and Muthuramakrishnan
  Venkitasubramaniam.
\newblock {$\ell$}-diversity: Privacy beyond {$k$}-anonymity.
\newblock In \emph{Proceedings of the 22nd International Conference on Data
  Engineering (ICDE)}, page~24, 2006.
\newblock \doi{10.1109/ICDE.2006.1}.

\bibitem[Marcotte et~al.(2023)Marcotte, Rush, and Ogden-Schuette]{marcotte2023}
John~E. Marcotte, Sarah Rush, and Kelly Ogden-Schuette.
\newblock Tiered access to research data for secondary analysis.
\newblock \emph{Journal of Privacy and Confidentiality}, 13\penalty0 (2), 2023.
\newblock \doi{10.29012/jpc.825}.

\bibitem[Massell(2005)]{massell2005}
Paul~B. Massell.
\newblock Protecting sensitive cells in a cell suppression program using
  sliding protection.
\newblock Working Paper SSS2005-02, U.S. Census Bureau, 2005.
\newblock URL
  \url{https://www.census.gov/library/working-papers/2005/adrm/sss2005-02.html}.

\bibitem[McConnell et~al.(2011)McConnell, Mehlhorn, N{\"a}her, and
  Schweitzer]{mcconnell2011}
Ross~M. McConnell, Kurt Mehlhorn, Stefan N{\"a}her, and Pascal Schweitzer.
\newblock Certifying algorithms.
\newblock \emph{Computer Science Review}, 5\penalty0 (2):\penalty0 119--161,
  2011.
\newblock \doi{10.1016/j.cosrev.2010.09.009}.

\bibitem[Nabar et~al.(2006)Nabar, Marthi, Kenthapadi, Mishra, and
  Motwani]{nabar2006}
Shubha~U. Nabar, Bhaskara Marthi, Krishnaram Kenthapadi, Nina Mishra, and
  Rajeev Motwani.
\newblock Towards robustness in query auditing.
\newblock In \emph{Proceedings of the 32nd International Conference on Very
  Large Data Bases}, pages 151--162, 2006.
\newblock URL \url{https://www.vldb.org/conf/2006/p151-nabar.pdf}.

\bibitem[Okoniewski et~al.(2024)Okoniewski, Wiegand, Coman~Schmid, Bolliger,
  Bovino, Belluco, W{\"u}st, Byrde, Maffioletti, and Rinn]{okoniewski2024}
Michal~J. Okoniewski, Anna Wiegand, Diana Coman~Schmid, Christian Bolliger,
  Cristian Bovino, Mattia Belluco, Thomas W{\"u}st, Olivier Byrde, Sergio
  Maffioletti, and Bernd Rinn.
\newblock {Leonhard Med}, a trusted research environment for processing
  sensitive research data.
\newblock \emph{Journal of Integrative Bioinformatics}, 21\penalty0
  (3):\penalty0 20240021, 2024.
\newblock \doi{10.1515/jib-2024-0021}.

\bibitem[{OpenSAFELY}(n.d{\natexlab{a}})]{opensafelyreview}
{OpenSAFELY}.
\newblock Review process for release requests.
\newblock \url{https://docs.opensafely.org/outputs/output-checking/},
  n.d{\natexlab{a}}.
\newblock Accessed 13 December 2026.

\bibitem[{OpenSAFELY}(n.d{\natexlab{b}})]{opensafelyworkflow}
{OpenSAFELY}.
\newblock {OpenSAFELY} in detail.
\newblock \url{https://www.opensafely.org/os-in-detail/}, n.d{\natexlab{b}}.
\newblock Accessed 21 November 2026.

\bibitem[O'Sullivan and Wilde(2023)]{osullivan2019}
Katherine~K. O'Sullivan and Katie~J. Wilde.
\newblock A profile of the {Grampian} {Data} {Safe} {Haven}, a regional
  {Scottish} safe haven for health and population data research.
\newblock \emph{International Journal of Population Data Science}, 4\penalty0
  (2):\penalty0 1817, 2023.
\newblock \doi{10.23889/ijpds.v4i2.1817}.

\bibitem[Preen et~al.(2025)Preen, Albashir, Davy, and Smith]{acro}
Richard~J. Preen, Maha Albashir, Simon Davy, and Jim Smith.
\newblock A multi-language toolkit for the semi-automated checking of research
  outputs.
\newblock \emph{IEEE Transactions on Privacy}, 2:\penalty0 55--66, 2025.
\newblock \doi{10.1109/TP.2025.3566052}.
\newblock The ACRO and SACRO tools: \url{https://github.com/AI-SDC/ACRO}.

\bibitem[{SafePod Network}(n.d{\natexlab{a}})]{safepod}
{SafePod Network}.
\newblock About a {SafePod}.
\newblock \url{https://safepodnetwork.ac.uk/about-a-safepod/},
  n.d{\natexlab{a}}.
\newblock Accessed 13 December 2026.

\bibitem[{SafePod Network}(n.d{\natexlab{b}})]{safepoint}
{SafePod Network}.
\newblock {SafePoint}.
\newblock \url{https://safepodnetwork.ac.uk/safepoint/}, n.d{\natexlab{b}}.
\newblock Accessed 13 December 2026.

\bibitem[Sparks et~al.(2008)Sparks, Carter, Donnelly, O'Keefe, Duncan,
  Keighley, and McAullay]{sparks2008}
Ross Sparks, Chris Carter, John~B. Donnelly, Christine~M. O'Keefe, Jodie
  Duncan, Tim Keighley, and Damien McAullay.
\newblock Remote access methods for exploratory data analysis and statistical
  modelling: {Privacy-Preserving Analytics}.
\newblock \emph{Computer Methods and Programs in Biomedicine}, 91\penalty0
  (3):\penalty0 208--222, 2008.
\newblock \doi{10.1016/j.cmpb.2008.04.001}.

\bibitem[{Statistical Disclosure Control Expert Group}(2026)]{sdcadmin2026}
{Statistical Disclosure Control Expert Group}.
\newblock Statistical disclosure control for tables produced from
  administrative data.
\newblock {UK Government Analysis Function},
  \url{https://analysisfunction.civilservice.gov.uk/policy-store/sdc-for-tables-produced-from-administrative-data/},
  2026.
\newblock Accessed 13 December 2026.

\bibitem[Zhang et~al.(2020)Zhang, Yu, Sun, Li, Xu, and Wang]{zhang2020}
Bo~Zhang, Ruotong Yu, Haipei Sun, Yanying Li, Jun Xu, and Hui Wang.
\newblock Privacy for all: Demystify vulnerability disparity of differential
  privacy against membership inference attack.
\newblock arXiv:2001.08855, 2020.
\newblock URL \url{http://arxiv.org/abs/2001.08855v1}.

\bibitem[Zhang et~al.(2022)Zhang, Yan, and Malin]{zhang2022a}
Ziqi Zhang, Chao Yan, and Bradley~A. Malin.
\newblock Membership inference attacks against synthetic health data.
\newblock \emph{Journal of Biomedical Informatics}, 125:\penalty0 103977, 2022.
\newblock \doi{10.1016/j.jbi.2021.103977}.

\end{thebibliography}

\end{document}